\documentclass[aps,prl,10pt,twocolumn,superscriptaddress,nofootinbib,floatfix]{revtex4-2}
\usepackage{amsmath,amsthm,mathtools}
\usepackage[T1]{fontenc}
\usepackage{lmodern}
\usepackage{amssymb}
\usepackage{graphicx}
\usepackage{booktabs}
\usepackage[hidelinks]{hyperref}
\usepackage{enumitem}
\usepackage{placeins}
\newcommand{\ket}[1]{|#1\rangle}
\newcommand{\bra}[1]{\langle #1|}
\newcommand{\e}{\mathrm{e}}
\newcommand{\ii}{\mathrm{i}}
\newcommand{\dd}{\delta}

\newcommand{\id}{\mathbb{I}}

\begin{document}

\title{Optimal preparation of W states by fractional revival on symmetric spin junctions}

\author{Lucía Morey}
\affiliation{Centre de recherches mathématiques, Université de Montréal, Montréal (Québec) H3C 3J7, Canada}
\author{Rafael I. Nepomechie}
\affiliation{Department of Physics, University of Miami, Coral Gables, Florida 33124, USA}
\author{Christino Tamon}
\affiliation{Department of Computer Science, Clarkson University, Potsdam, New York 13699, USA}
\author{Luc Vinet}
\affiliation{Centre de recherches mathématiques, Université de Montréal, Montréal (Québec) H3C 3J7, Canada}
\affiliation{Département de physique, Université de Montréal, Montréal (Québec) H3C 3J7, Canada}

\date{\today}

\begin{abstract}
We use fractional revival on symmetric spin junctions to prepare W states among distant qubits, starting from any of them. Revival on the ends requires simultaneous periodicity, up to individual phases, of two effective chains. Symmetry and unitarity limit balanced sharing in one period to four ends. Local phase gates between periods overcome this bound without changing the couplings. The least number of periods equals the optimal query count for exact Grover search. Hahn junctions attain it for any number and length of the arms, with phase gates between periods on the launching qubit only.
\end{abstract}

\maketitle

\paragraph*{Introduction.}
Letting a single excitation spread coherently among
distant qubits under a fixed Hamiltonian allows
multipartite entanglement to be generated in a
single step without resorting to a sequence of
quantum gates.
When the excitation is shared among $m$ qubits with
amplitudes of equal magnitude, the resulting state is,
up to local phases, the W state \cite{DVC2000}
\begin{equation}\label{Wstate}
\ket{\mathrm W_m}=\frac{1}{\sqrt m}
\big(\ket{10\cdots0}+\ket{010\cdots0}
+\cdots+\ket{0\cdots01}\big),
\end{equation}
which finds applications in leader election and
message transmission in anonymous quantum networks
\cite{DP2006,LMW2018}.
Single-step preparation was demonstrated on
superconducting processors with three equally coupled
qubits \cite{Neeley2010}.
Recent experiments with engineered couplings have
generated a Bell state across a five-qubit chain
and a W state on the corners of a $3\times3$ grid
\cite{Wang2026}, as well as W states on chains of up
to seven qubits and on a $3\times2$ lattice
\cite{Romeiro2026}.

The design of such devices builds on the theory of
perfect state transfer (PST), whereby a localized
excitation is transferred to another site with unit
probability at time $T$
\cite{Bose2007,Christandl2004,Albanese2004,Kay2010}.
Determining the couplings and fields from a prescribed
spectrum is an inverse problem for which
orthogonal polynomials provide closed-form solutions
in several instances \cite{Albanese2004,VZ2012how}.
Fractional revival (FR) generalizes PST by allowing
an excitation initially localized at one end of
a chain to be shared exclusively between its two
ends; balanced FR generates a Bell state
\cite{GVZ2016,Banchi2015}.
FR on sets of vertices of more general graphs has
also been studied \cite{Chan2019,Chan2020}.

More general single-excitation superpositions can
be engineered on chains \cite{Kay2017gen,Kay2017fr}
or obtained using ancillary sites and timed pulses
\cite{MK2019}.
D'Amico, Lovett and Spiller showed that branched
chains can generate W states on distant outputs
from a designated input site \cite{DLS2007}.

In contrast, we seek to prepare W states among
distant qubits that can serve interchangeably as
inputs and outputs, without reconfiguring the network.
On symmetric junctions, where identical chains are
connected to a common hub, symmetry and unitarity
limit balanced sharing in one revival period to
four ends.
Local phase gates between periods overcome this
restriction without changing the couplings, and
Hahn junctions do so in the least number of periods,
which equals the optimal query count for exact
Grover search \cite{Grover1997,Long2001,DH2009}.
On Hahn junctions with three or more arms, phase
gates between revivals implement every unitary transformation
of the single-excitation states of the ends exactly \cite{companion}.

\paragraph*{Junctions.}

\begin{figure}[t]
\centering
\includegraphics{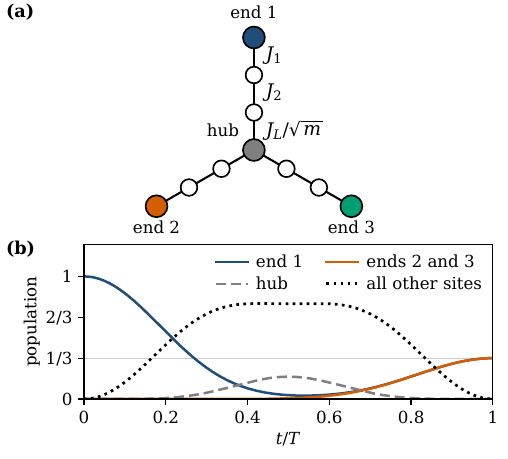}
\caption{(a) A junction with $m=3$ arms of $L=3$ sites.
(b) Populations as functions of time for the Hahn
junction with $L=3$ and $\dd=1/3$: at $T$ the excitation
launched from end $1$ is found on the three ends with
probability $1/3$ each, and nowhere else. Drawn by a Python script written with AI assistance (see the AI Use Disclosure).}
\label{fig1}
\end{figure}

We consider a junction of $m$ identical spin chains
connected to a common hub, a variant of the star graphs of Refs.~\cite{CT13,star}.
Each arm consists of $L$ sites, so that the network
comprises $mL+1$ sites [Fig.~\ref{fig1}(a)].
The sites of each arm are labelled by $n=0,\dots,L-1$,
with $n=0$ corresponding to the free endpoint and
$n=L-1$ to the site adjacent to the hub $c$.

The dynamics is governed by the XX Hamiltonian
\begin{equation}\label{H}
\begin{split}
\hat H={}&\frac12\sum_{\langle ij\rangle}J_{ij}
\big(\sigma^x_i\sigma^x_j+\sigma^y_i\sigma^y_j\big)\\
&+\frac12\sum_iB_i\big(\sigma^z_i+1\big),
\end{split}
\end{equation}
where $\langle ij\rangle$ denotes a pair of connected
sites, $J_{ij}$ the corresponding coupling and $B_i$
the local field at site $i$.
Along each arm, $J_n$ is the coupling between sites
$n-1$ and $n$, and $B_n$ is the field at site $n$.
Each arm is coupled to the hub with strength
$J_L/\sqrt m$, and the field at the hub is $B_L$. 

The Hamiltonian conserves the number of excitations.
In the single-excitation sector, spanned by the states
$\ket j$ with spin up at site $j$ and all other spins
down, it takes the form
\begin{equation}\label{H1}
\begin{split}
H={}&\sum_j B_j\ket j\bra j\\
&+\sum_{\langle ij\rangle}J_{ij}
\big(\ket i\bra j+\ket j\bra i\big).
\end{split}
\end{equation}

The Hamiltonian is invariant under permutations of
the arms. To obtain its block decomposition, it is
sufficient to consider the cyclic permutation $C$,
which sends arm $a$ to arm $a+1$ modulo $m$ and leaves
the hub fixed. Let $\ket{n^{(a)}}$ denote the state
with the excitation at site $n$ of arm $a$.
Introducing the Fourier basis
\begin{equation}\label{fourier}
\ket n_k=\frac1{\sqrt m}\sum_{a=1}^m
\omega^{-k(a-1)}\ket{n^{(a)}},
\end{equation}
where $\omega=\e^{2\pi\ii/m}$, $n=0,\dots,L-1$ and $k=0,\dots,m-1$,
we have $C\ket n_k=\omega^k\ket n_k$.
Since $H$ commutes with $C$, it preserves the
corresponding symmetry sectors.

In the symmetric sector ($k=0$), the contributions
of the $m$ arms add coherently at the hub, giving
an effective coupling $J_L$. The states
$\ket0_0,\dots,\ket{L-1}_0,\ket c$ thus form an
effective chain of $L+1$ sites, described by the Jacobi matrix $J_+$, a real
symmetric tridiagonal matrix with diagonal entries
$B_0,\dots,B_L$ and nonzero off-diagonal entries
$J_1,\dots,J_L$.
In the other sectors ($k=1,\dots,m-1$), the coupling
to the hub vanishes since
$\sum_a\omega^{-k(a-1)}=0$.
Each of these sectors is therefore described by the
same Jacobi matrix $J_-$, obtained from $J_+$ by
deleting its last row and column.
The Hamiltonian is consequently unitarily equivalent to
\begin{equation}\label{blocks}
H\simeq J_+\oplus J_-^{\oplus(m-1)}.
\end{equation}

An excitation initially localized at the endpoint
of arm $1$ has equal components in all symmetry
sectors, while the endpoint state in the symmetric
sector is the W state on the $m$ endpoints, with
the intermediate spins in their ground states:
\begin{equation}\label{split}
\begin{split}
\ket{0^{(1)}}&=\frac1{\sqrt m}
\sum_{k=0}^{m-1}\ket0_k,\\
\ket{\mathrm W_m}&=\ket0_0=\frac1{\sqrt m}
\sum_{a=1}^m\ket{0^{(a)}}.
\end{split}
\end{equation}

\paragraph*{Fractional revival.}

Since the arms are interchangeable, we consider an
excitation launched from the endpoint of arm $1$ and
require that, at a time $T>0$, it be supported
exclusively on the endpoints.
The permutations of the remaining arms leave the initial
state invariant and commute with $H$. The amplitudes
at their endpoints must therefore be equal, and the
revival condition takes the form
\begin{equation}\label{FR}
\e^{-\ii TH}\ket{0^{(1)}}=
\alpha\ket{0^{(1)}}+\beta\sum_{a=2}^m\ket{0^{(a)}}.
\end{equation}

Expressing both sides of \eqref{FR} in the Fourier
basis using \eqref{split}, and equating the components
in each symmetry sector, we obtain the equivalent
conditions
\begin{equation}\label{returns}
\begin{split}
\e^{-\ii TJ_+}\ket0_0
&=\big[\alpha+(m-1)\beta\big]\ket0_0,\\
\e^{-\ii TJ_-}\ket0_k
&=(\alpha-\beta)\ket0_k,\qquad k=1,\dots,m-1.
\end{split}
\end{equation}
Fractional revival on the junction thus requires
simultaneous returns to the first site of the two
effective chains.

Every eigenvector of a Jacobi matrix with nonzero
off-diagonal entries has a nonzero first component:
otherwise the three-term recurrence would force all
its components to vanish. A return to the first site
thus requires all eigenstates to acquire the same phase,
making the entire chain periodic up to that phase.

Fractional revival on the junction occurs if and only
if the two effective chains are periodic at the same
time $T$, the revival period, with generally different phases
$\e^{-\ii\theta_0}$ and $\e^{-\ii\theta_1}$.
In spectral terms, this amounts to requiring that
\begin{equation}\label{lattices}
\begin{split}
\operatorname{spec}J_+&
\subset\frac{\theta_0}{T}+\frac{2\pi}{T}\mathbb Z,\\
\operatorname{spec}J_-&
\subset\frac{\theta_1}{T}+\frac{2\pi}{T}\mathbb Z.
\end{split}
\end{equation}
The two spectra must therefore lie on lattices with
the same spacing but generally different offsets
\cite{companion}.

Identifying the return amplitudes in \eqref{returns}
with the respective phases, we obtain
\begin{equation}\label{amp}
\beta=\frac{\e^{-\ii\theta_0}-\e^{-\ii\theta_1}}{m},
\qquad
\alpha=\e^{-\ii\theta_1}+\beta.
\end{equation}
\paragraph*{The $m$-port.}

At revival, the symmetric sector acquires the phase $\e^{-\ii\theta_0}$ and the other sectors $\e^{-\ii\theta_1}$. On the span of the endpoint states the evolution, up to the phase $\e^{-\ii\theta_1}$, is
\begin{equation}\label{mport}
V=\id+(\e^{-\ii\Delta}-1)P,\qquad
\Delta=\theta_0-\theta_1,
\end{equation}
where $P=\ket{\mathrm W_m}\bra{\mathrm W_m}$. The resulting unitary multiport has constant diagonal entries and constant off-diagonal entries, and is therefore invariant under port permutations. Up to a global phase, the same operation arises from equally coupled optical modes \cite{Jex1995} or a continuous-time walk on the complete graph $K_m$, with adjacency matrix $mP-\id$, at time $\Delta/m$. The junction thus realizes this all-to-all operation between distant qubits without coupling them directly.

For $\Delta=\pi$, $V=\id-2P$ is, up to a sign, the Grover diffusion operator \cite{Grover1997}, previously considered for fully connected superconducting qubits \cite{Geller2015}. The exact return of the intermediate spins to their ground states allows successive applications of the multiport interspersed with local gates.

\paragraph*{The one-period bound.}

The output \eqref{FR} is balanced when $|\alpha|^2=|\beta|^2=1/m$. From \eqref{amp}, $|\beta|^2=4\sin^2(\Delta/2)/m^2$; since normalization then gives $|\alpha|^2=1/m$, balance amounts to
\begin{equation}\label{balance}
\sin^2\frac{\Delta}{2}=\frac m4.
\end{equation}
The balance condition admits solutions only for
$m=2,3,4$, with $\Delta=\pm\pi/2,\pm2\pi/3,\pi$,
respectively, modulo $2\pi$.
For $m\geq5$, the population at each of the other
ends is at most $4/m^2<1/m$.
In the language of continuous-time quantum walks,
balanced W-state preparation from every input
corresponds to instantaneous uniform mixing on
the effective complete graph.
Our bound thus recovers the known result that
only $K_2$, $K_3$ and $K_4$ among nontrivial
complete graphs exhibit instantaneous uniform
mixing \cite{Ahmadi2003}.

The obstruction is independent of the junction geometry. Suppose the symmetries of a network act two-transitively on $m$ target sites: any ordered pair of distinct targets can be mapped to any other by a site permutation preserving both $H$ and the target set. Arm permutations have this property. Two-transitivity is required on the targets only, not on the whole network. It imposes the same structure as above on the transition amplitudes: a common diagonal $\alpha$ and off-diagonal $\beta$. By transitivity, if an excitation launched from
one target revives exclusively on the targets,
the same holds for an excitation launched from
any target. Unitarity requires orthogonal outputs from distinct inputs, hence
\begin{equation}\label{ortho}
2\,\mathrm{Re}(\bar\alpha\beta)+(m-2)|\beta|^2=0.
\end{equation}
For balanced outputs, the relative phase $\chi$ of $\alpha$ and $\beta$ must therefore satisfy $\cos\chi=-(m-2)/2$, impossible for $m>4$ \cite{companion}.

The bound does not apply to an excitation launched
from the hub, whose state lies in the symmetric sector:
with $J_+$ designed for perfect state
transfer between its ends, it reaches
$\ket{\mathrm W_m}$ in one step for any $m$.
The obstruction comes from requiring the targets
themselves, equivalent under a two-transitive symmetry,
to serve as inputs.

\paragraph*{Phase gates.}

Repeating revival periods alone cannot overcome
the one-period bound, since
$V^k=\id+(\e^{-\ii k\Delta}-1)P$
has the same structure as $V$.
Intervening phase gates are therefore essential
for $m>4$: by changing the relative phases of
the amplitudes, they modify the interference
during the subsequent revival period.

Local gates $\e^{\ii\varphi_j(\sigma^z_j+1)/2}$
on the endpoint qubits change the phases but
not the moduli of the amplitudes.
On the endpoint subspace they give
$D=\mathrm{diag}(\e^{\ii\varphi_1},\dots,\e^{\ii\varphi_m})$,
and $k$ periods interspersed with phase layers
implement $D_kVD_{k-1}V\cdots VD_1VD_0$,
with a fixed multiport $V$.
The $z$ rotations can be implemented by detuning
pulses or, with parametrically driven couplers,
suitably coordinated shifts of the drive phases
\cite{McKay2017,Roy2025,companion}.
Alternating fixed multiports with phase gates
is used in optics \cite{Saygin2020,Pereira2020};
intermediate phase gates on interior sites have also been used
to route excitations and prepare W states on
spin networks \cite{Alsulami2024}.

\paragraph*{The least number of periods.}

For a normalized state $\ket\psi$ supported on the
endpoints, let $\psi_1=\langle0^{(1)}|\psi\rangle$
be the amplitude at the launching end.
The Fubini--Study distance \cite{BZ2017} between
$\ket\psi$ and the initial state $\ket{0^{(1)}}$
is the angle
$\xi=d_{\rm FS}(\ket{0^{(1)}},\ket\psi)=\arccos|\psi_1|$.
Phase gates leave $\xi$ unchanged, since they
preserve $|\psi_1|$, but they can affect its increase
during the next revival period.

With the angle $\vartheta$ defined by
$\sin\vartheta=1/\sqrt m$, $0<\vartheta\leq\pi/4$,
we obtain from \eqref{mport}
\begin{equation}\label{t1Vt1}
\begin{split}
\big|\bra{0^{(1)}}V\ket{0^{(1)}}\big|
&=\frac{|m-1+\e^{-\ii\Delta}|}{m}\\
&\geq 1-\frac{2}{m}=\cos 2\vartheta.
\end{split}
\end{equation}
The Fubini--Study distance between $\ket{0^{(1)}}$
and $V\ket{0^{(1)}}$ is therefore at most
$2\vartheta$.

By the triangle inequality and the invariance
of this distance under unitary transformations,
\[
d_{\rm FS}(\ket{0^{(1)}},V\ket\psi)
\leq d_{\rm FS}(\ket{0^{(1)}},V\ket{0^{(1)}})+\xi
\leq2\vartheta+\xi.
\]
Each revival period can thus increase $\xi$ by
at most $2\vartheta$, irrespective of the state
entering the multiport.

Initially, $\ket\psi=\ket{0^{(1)}}$ and $\xi=0$,
whereas for a balanced W state,
$|\psi_1|=1/\sqrt m$ and hence
$\xi=\pi/2-\vartheta$.
The number of revival periods required to reach
a balanced W state is therefore bounded from below by
\begin{equation}\label{kappa}
\kappa(m)=\left\lceil\frac{\pi}{4\vartheta}
-\frac12\right\rceil.
\end{equation}
This bound holds for arbitrary sequences of local
phase gates and for any relative revival phase
$\Delta$.

\begin{figure}[t]
\centering\includegraphics{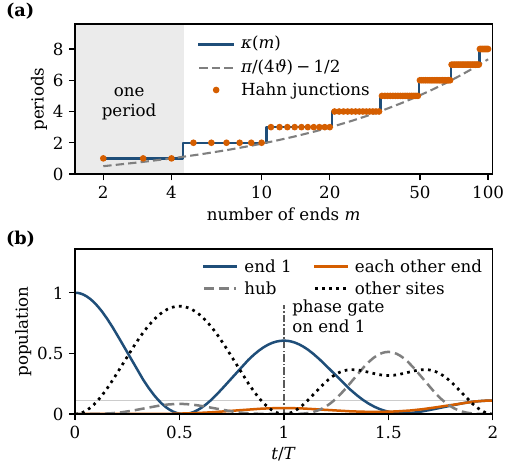}
\caption{(a) Least number of revival periods $\kappa(m)$, Eq.~\eqref{kappa}, for a balanced W state on $m$ ends launched from one of them, with phase gates between periods (dashed: $\pi/(4\vartheta)-1/2$). Dots: Hahn junctions with $\dd=1/4,1/3,1/2$ for $m=2,3,4$, and $\dd=1/2$ with phase gates on the launching end for $m\ge5$. (b) Populations for $m=9$, $L=2$ and $\dd=1/2$, with the phase $\varphi\simeq2.605$ on end 1 at $t=T$: at $t=2T$ each end has population $1/9$ and the other sites are empty.}
\label{figperiods}
\end{figure}

This lower bound coincides with the optimal query
count for exact quantum search for a single marked
item among $m$ candidates \cite{Long2001,DH2009},
although here the launching site is known and
revival periods are counted rather than oracle calls.
The bound is one for $m=2,3,4$ and grows as
$(\pi/4)\sqrt m$ [Fig.~\ref{figperiods}(a)].
Since it depends only on $V$, the bound also applies
to revival on two-transitive target sets and, for any
walk times and phase layers, to alternating quantum
walks on $K_m$ \cite{MarshWangPRA2021}, which can reach
the uniform state exactly \cite{WangJiangLi2025}.
We now construct junctions and phase-gate
sequences that attain this bound.

\paragraph*{Hahn junctions.}

The lattice conditions \eqref{lattices} prescribe spectra of a Jacobi matrix and its truncation. In units of the lattice spacing ($T=2\pi$), choose
\[
\operatorname{spec}J_+=\{0,1,\dots,L\},\quad
\operatorname{spec}J_-=\{k-\dd\}_{k=1}^L,
\]
with $0<\dd<1$, so that the relative phase is $\Delta=2\pi\dd$. Strict interlacing guarantees a unique Jacobi matrix $J_+$ with positive off-diagonal entries and these spectral data \cite{Hochstadt1974,GrayWilson1976}.

The first-site weights of this matrix are those of Hahn polynomials with parameters $-L-1+\dd$ and $-L-\dd$ \cite{KLS,companion}. Their recurrence coefficients yield the couplings and fields in closed form:
\begin{align}
B_n&=\frac{(2L-n)(L-n-\dd)}{2(2L-2n-1)}\nonumber\\
&\quad+\frac{n(L-n+\dd)}{2(2L-2n+1)},\label{Bn}\\
J_n^2&=\frac{n(2L-n+1)(L-n+\dd)(L-n+1-\dd)}{4(2L-2n+1)^2},\label{Jn}
\end{align}
for $0\leq n<L$ and $1\leq n<L$, respectively. At the hub,
\begin{equation}\label{hub}
B_L=L\dd,\qquad J_L^2=\tfrac12\dd(1-\dd)L(L+1).
\end{equation}

For $m=2$, $3$ and $4$, the lower bound is $\kappa(m)=1$.
The Hahn junctions with $\dd=1/4$, $1/3$ and $1/2$,
respectively, satisfy the balance condition \eqref{balance}
and generate a W state in one revival period, irrespective
of the length of the arms. For instance, for $m=3$ and
$\dd=1/3$, the output amplitudes on the three endpoints
are $(\ii,\e^{-\ii\pi/6},\e^{-\ii\pi/6})/\sqrt3$,
as illustrated in Fig.~\ref{fig1}(b).

For $m\geq5$, we choose $\dd=1/2$, so that the
multiport is the reflection $V=\id-2P$, and apply
phase gates only to the launching qubit.
Since these operations preserve the permutation symmetry
of the remaining arms, the dynamics is confined to the
two-dimensional subspace spanned by $\ket{0^{(1)}}$
and the uniform state of the other endpoints,
$\ket{\mathrm W'}=(m-1)^{-1/2}\sum_{a=2}^m\ket{0^{(a)}}$.
In this basis, the target state reads
\begin{equation}\label{Wplane}
\ket{\mathrm W_m}=\sin\vartheta\,\ket{0^{(1)}}
+\cos\vartheta\,\ket{\mathrm W'}.
\end{equation}

In the real plane spanned by these two basis vectors,
$V$ acts as a reflection about the line orthogonal
to $\ket{\mathrm W_m}$. A phase gate of angle $\pi$
on the launching qubit acts on the endpoint subspace as
$O=\id-2\ket{0^{(1)}}\bra{0^{(1)}}$, a reflection about
the line spanned by $\ket{\mathrm W'}$.
The product of these two reflections is, up to an
overall sign, a rotation through $2\vartheta$.
Alternating revival periods with these phase gates
therefore increases the angle $\xi$ by exactly
$2\vartheta$ per period, provided that the resulting
angle does not exceed $\pi/2$.

The bound on the angular progress per period is thus
saturated by these rotations. This is the
geometry of Grover's algorithm \cite{Grover1997},
traversed in reverse: $V$ is, up to an overall sign,
the Grover diffusion operator, while $O$ plays the
role of the oracle.

In general, the last rotation must be adjusted to reach
the balanced state exactly, as in exact amplitude amplification \cite{BHMT2002};
here only the phase gate is adjusted, $V$ being fixed. After $\kappa-1$ periods,
with phase gates of angle $\pi$ between them, the state
is, up to an overall phase,
$\cos\eta\,\ket{0^{(1)}}-\sin\eta\,\ket{\mathrm W'}$,
where $\eta=2(\kappa-1)\vartheta$ and $\kappa=\kappa(m)$.
Instead of applying another phase gate of angle $\pi$,
we apply a phase gate $G_\varphi$ of angle $\varphi$
to the launching qubit before the last revival period.
The output state is thus
\[
VG_\varphi(VO)^{\kappa-2}V\ket{0^{(1)}}.
\]
Its amplitude
at the launching endpoint is, up to an overall phase,
$\cos2\vartheta\cos\eta\,\e^{\ii\varphi}+\sin2\vartheta\sin\eta$.
Requiring its squared modulus to be $1/m$ gives
\begin{equation}\label{cosphi}
\cos\varphi=
-\frac{\cos2\vartheta+\cos4\vartheta\cos2\eta}
{\sin4\vartheta\sin2\eta}.
\end{equation}
Since the remaining endpoints are equivalent, their
populations are then also equal to $1/m$.

The existence of such a phase follows from the
definition of $\kappa(m)$, which ensures that
$\eta<\pi/2-\vartheta\leq\eta+2\vartheta<\pi/2+\vartheta$.
Since $\kappa\geq2$, we also have $\eta\geq2\vartheta$,
so that
\[
\cos^2(\eta-2\vartheta)\geq\frac1m\geq\cos^2(\eta+2\vartheta).
\]
As $\varphi$ varies from $0$ to $\pi$, the population
at the launching endpoint varies continuously between
these two values and therefore reaches $1/m$.

Two periods suffice for junctions with five to ten
arms, with $\varphi\simeq2.398$ for $m=5$ and $\varphi\simeq2.605$
for $m=9$ [Fig.~\ref{figperiods}(b)]. Three periods
suffice for up to twenty arms, and eight for a hundred.
Hahn junctions thus attain the lower bound
\eqref{kappa} for every $m$ and every arm length $L$,
with phase control on the launching qubit only,
apart from final local phase corrections.

For $m\geq5$, exact amplitude amplification is thus achieved at the optimal cost while keeping one of the two elementary operations a fixed reflection:
the diffusion operator in our construction and the
oracle in Ref.~\cite{Roy2022}.
More general exact-search protocols with one fixed phase have been developed in Ref.~\cite{LiLi2023}.

\paragraph*{Durations and robustness.}
Optimality here counts periods, not physical duration. For $\mathrm W_3$ with $L=2$, $TJ_{\max}\simeq3.1$, where $J_{\max}$ is the largest physical coupling. At $J_{\max}/2\pi=10$\,MHz, preparation takes about $50$\,ns, comparable to the $56$\,ns Bell-state experiment \cite{Wang2026}. Two-period $\mathrm W_9$ preparation with $L=2$ takes about $100$\,ns at the same coupling, plus one phase gate.

Numerical simulations with static disorder $J\to J(1+\epsilon)$ and $B\to B+\zeta J_{\max}$ (Gaussian variables of standard deviation $0.05$) yield average fidelities of $0.977$ and $0.970$, respectively, for $\mathrm W_3$ and two-period $\mathrm W_9$ preparation with $L=2$. For $\mathrm W_9$, a Gaussian phase-gate error of standard deviation $0.1$\,rad alone gives a mean infidelity of $2.4\times10^{-3}$. For $\mathrm W_3$, pure dephasing on every site with a qubit dephasing time $T_\phi=40\,\mu$s gives an infidelity of $1.5\times10^{-3}$ \cite{companion}.

Three-arm junctions fit degree-three nodes of the heavy-hexagon lattice \cite{Chamberland2020}; square lattices accommodate up to four arms. For more arms, a bus resonator could serve as the hub, since a single excitation involves only its vacuum and one-photon states; ten transmons coupled to a common bus have been entangled \cite{Song2017}.

\paragraph*{Conclusion.}
Fractional revival provides a repeatable collective operation on distant qubits that can serve interchangeably as inputs and outputs. Two-transitive symmetry and unitarity limit balanced sharing in one period to four targets, but local phase gates overcome this obstruction with as many periods as an exact Grover search takes queries. Our Hahn junctions realize the optimal protocol with fixed couplings and phase control of only the launching qubit between periods. The estimated evolution times, couplings and connectivity motivate experimental tests on superconducting processors.

\begin{acknowledgments}
We thank N.~Crampé and A.~Zhedanov for fruitful discussions.
The research of L.V. is supported in part by a Discovery Grant from the Natural Sciences and Engineering Research Council of Canada (NSERC).
L.M. holds a postdoctoral fellowship supported by this grant.
R.I.N. is supported in part by the National Science Foundation under Grants PHY 2310594 and PHY 2609869.
C.T. is supported by the National Science Foundation under Grant ExpandQISE OSI 2427020.
\end{acknowledgments}

\paragraph*{AI Use Disclosure.}
Claude Opus 5.5, Claude Fable 5.1 (Anthropic) and ChatGPT Pro (GPT-6.2, OpenAI) were used under the direction of the authors.
They assisted with parts of the derivations and with the preparation and revision of the manuscript, and the Python scripts of the numerical calculations, of the verifications and of the figures were written with their assistance.
The authors checked the derivations and the numerical results and take full responsibility for the content of the Letter.

\paragraph*{Data availability.} The scripts that produce the figures and the numerical verifications of this Letter are available at \href{https://doi.org/10.5281/zenodo.24979102}{doi:10.5281/zenodo.24979102}.

\end{document}